\pdfoutput=1
\documentclass[%
 reprint,
superscriptaddress,
 amsmath,amssymb,
prb,
floatfix,
]{revtex4-2}
\usepackage{graphicx}%
\usepackage{dcolumn}%
\usepackage{bm}%
\usepackage{braket}

\begin{document}

\title{Stacking- and component-dependent origins of optical spin currents in a nickel telluride heterostructure}%

\author{Souren Adhikary}
\email{ADHIKARY.Souren@nims.go.jp}
\affiliation{Research Center for Materials Nanoarchitectonics (MANA), National Institute for Materials Science (NIMS), Namiki 1-1, Tsukuba 305-0044, Japan}
\author{Tomoaki Kameda}
\affiliation{Department of Nanotechnology for Sustainable Energy, School of Science and Technology, Kwansei Gakuin University, 1 Gakuen-Uegahara, Sanda 669-1330, Japan}
\affiliation{Research Center for Materials Nanoarchitectonics (MANA), National Institute for Materials Science (NIMS), Namiki 1-1, Tsukuba 305-0044, Japan}
\author{Katsunori Wakabayashi}
\email{WAKABAYASHI.Katsunori@nims.go.jp}
\affiliation{Research Center for Materials Nanoarchitectonics (MANA), National Institute for Materials Science (NIMS), Namiki 1-1, Tsukuba 305-0044, Japan}
\affiliation{Department of Nanotechnology for Sustainable Energy, School of Science and Technology, Kwansei Gakuin University, 1 Gakuen-Uegahara, Sanda 669-1330, Japan}
\affiliation{Center for Spintronics Research Network (CSRN), The University of Osaka, Toyonaka 560-8531, Japan}

\begin{abstract}
We study by first-principles calculations how Rashba states at an interface enter the optical spin response of the NiTe/NiTe$_2$ heterostructure, in which a monolayer with two Ni planes is stacked on a monolayer with one Ni plane. We resolve the intrinsic alternating spin-current response to linearly polarized light into $\mathbf{k}$ points and band pairs, and we find that its electronic origin depends on the spin component and on the stacking. In the most stable AA stacking, the out-of-plane-spin response at 0.22 eV comes mainly from transitions from the Rashba pair to a higher spin-split pair, and transitions between the two Rashba branches cancel because both branches are occupied. The in-plane-spin response at 0.61 eV comes from other spin-split bands. In the BC stacking, transitions involving the Rashba pair give most of both components. The Rashba pair of the AA stacking has a Rashba parameter of 0.80 eV$\cdot$\AA, and its band maximum lies 0.04 eV below the Fermi level. The Rashba parameter ranges from 0.23 to 1.02 eV$\cdot$\AA\ with the stacking, and the splitting vanishes in a centrosymmetric NiTe/NiTe$_2$ superlattice.
\end{abstract}

\maketitle

\section{Introduction}
An interface between two dissimilar centrosymmetric layers can break inversion symmetry and produce a Rashba spin splitting in a two-dimensional material. In Janus transition-metal dichalcogenides (TMDCs), first synthesized as MoSSe\cite{lu2017janus,zhang2017janus}, two different chalcogens on the two sides of the metal plane break the symmetry\cite{hu2018intrinsic,ahammed2020ultrahigh,karmakar2023giant,yu2021spin}, and the Rashba parameters are generally below 1 eV$\cdot$\AA\cite{yao2017manipulation,cheng2013spin,culcer2007generation}. The PtTe/PtTe$_2$ heterostructure, made by converting one layer of a PtTe$_2$ bilayer into PtTe, realizes the interface route with a Rashba parameter of 1.8 eV$\cdot$\AA\cite{feng2025giant}. However, its Rashba states lie about 1 eV below the Fermi level, which limits their direct access in transport near the Fermi level. Here we show that the Ni analogue, NiTe/NiTe$_2$, places the maximum of the Rashba pair 0.04 eV below the Fermi level, and that transitions from these states give a large part of the out-of-plane-spin optical response at 0.22 eV.

A Rashba spin splitting arises when spin--orbit coupling (SOC) acts on electrons in an inversion-asymmetric potential\cite{bychkov1984properties,vas1979spin,mi1986spin,bihlmayer2022rashba}. For a potential gradient along $z$, the Rashba Hamiltonian is $\mathcal{H}_R = \alpha_R (\hat{\mathbf{z}}\times\mathbf{k})\cdot\boldsymbol\sigma$, where $\mathbf{k}$ is the wave vector, $\boldsymbol\sigma$ is the Pauli spin matrix, and $\alpha_R$ is the Rashba parameter. Rashba SOC underlies the spin Hall effect\cite{sinova2004universal,jin2018imaging,konig2007quantum,hirsch1999spin,sinova2015spin}, the spin galvanic effect\cite{ganichev2002spin}, and the spin field-effect transistor\cite{datta1990electronic}, and it is central to spintronics\cite{wolf2001spintronics,chen2021spin,dieny2020opportunities,vzutic2004spintronics,manchon2015new}. Rashba splitting has been observed in semiconductor heterostructures\cite{luo1990effects,nitta1997gate,schultz1996rashba}, heavy-metal and topological-insulator surfaces\cite{lashell1996spin,koroteev2004strong,varykhalov2012ir,king2011large,zhu2011rashba}, and bulk polar crystals\cite{di2012electric,sakano2013strongly,ho2013separation}, whose Rashba strength decreases in the monolayer limit\cite{ishizaka2011giant,liebmann2016giant,ma2014emergence,krempasky2016entanglement,yang2020three}.

\begin{figure*}[htb]
\includegraphics[width=0.96\textwidth]{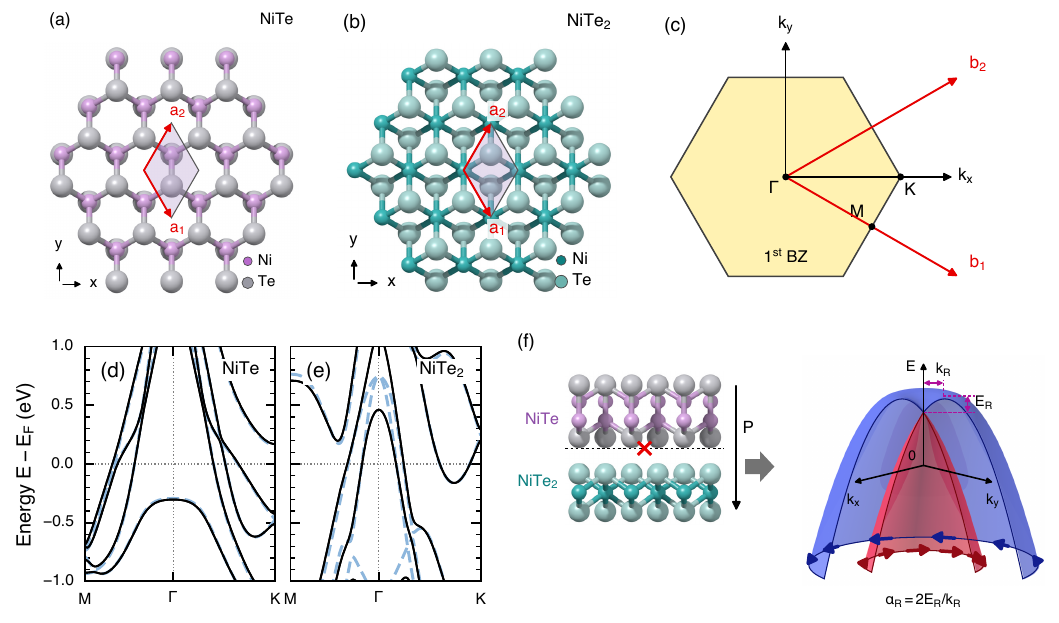}
\caption{\label{fig1} Top view of monolayer (a) NiTe and (b) NiTe$_2$. The shaded rhombus denotes the unit cell, with lattice vectors $\mathbf{a}_1=a(1/2,-\sqrt{3}/2,0)$ and $\mathbf{a}_2=a(1/2,\sqrt{3}/2,0)$. (c) First Brillouin zone (BZ) of both monolayers, where $\mathbf{b}_1$ and $\mathbf{b}_2$ are the reciprocal lattice vectors. Electronic band structure of monolayer (d) NiTe and (e) NiTe$_2$ along the M-$\Gamma$-K path, with SOC (black solid lines) and without SOC (light blue dashed lines). The dotted horizontal line indicates the Fermi level. (f) Side view of the NiTe/NiTe$_2$ heterostructure (left) and schematic Rashba spin splitting (right). The dashed horizontal line is the geometrical middle line, and the red cross indicates the absence of an inversion center. The inversion symmetry is broken by the different numbers of Ni layers in the two monolayers. This symmetry breaking allows an out-of-plane electric dipole moment ($\mathbf{P}$) and Rashba spin splitting. The arrows on the rims indicate the in-plane spin directions of the two branches.}
\end{figure*}

Heterobilayers of dissimilar TMDCs break inversion symmetry at the interface\cite{zhang2018rashba,wang2023electronic,sattar2021rashba,mehdipour2024first,yang2025effects}, and Rashba splitting has been reported for a TiS$_2$/TiSe$_2$ heterostructure\cite{bano2023coexistence} and for few-layer Bi$_2$Se$_3$/PtSe$_2$\cite{sattar2020tunable}. Rashba parameters of about 1 eV$\cdot$\AA\ give short spin-precession lengths, which helps device applications, although the required value also depends on the effective mass and the device length\cite{gupta2021dictates}. In PtTe/PtTe$_2$, PtTe has the same in-plane atomic structure as PtTe$_2$, which gives a well-matched interface\cite{feng2025giant}. NiTe and NiTe$_2$ also have similar lattice constants, and replacing Pt by Ni introduces 3$d$ states, which are more localized than the 5$d$ states of Pt. The 3$d$ states are expected to change the orbital energies and the interfacial hybridization, and thus the Rashba states.

Light can also drive spin currents through spin-split states, and the electronic states behind each component of the response decide its connection to the Rashba physics. In two-dimensional TMDCs, light induces spin Hall currents through the interband frequency-dependent spin conductivity (FDSC)\cite{habara2021optically,adhikary2024optically,kameda2025optically}. The polarization of light switches the nonlinear spin and charge Hall currents and their directions in NbSe$_2$\cite{habara2022nonlinear,habara2023symmetry}, and in Janus NbSSe, light linearly polarized along different directions drives linear spin currents with different spin components\cite{adhikary2025optically}. The FDSC sums the contributions of many interband transitions, among which the transitions involving the Rashba states form only one group.

In this work, we study the NiTe/NiTe$_2$ heterostructure, a heterostructure of a transition-metal monochalcogenide (TMMC) and a TMDC, by density functional theory (DFT)\cite{hohenberg1964inhomogeneous}. Both monolayers belong to the space group $P\bar{3}m1$ and have similar lattice constants, with a mismatch of 1.8\%. NiTe contains two Ni planes and NiTe$_2$ one [Fig.~1(f)], and the asymmetric layer sequence breaks inversion symmetry and allows an electric dipole moment ($\mathbf{P}$) along the out-of-plane direction. In the most stable stacking, the maximum of the Rashba pair lies 0.04 eV below the Fermi level. The Rashba parameter depends on the stacking, and the splitting vanishes in a centrosymmetric superlattice. We then resolve the FDSC into $\mathbf{k}$ points and band pairs. In the most stable stacking, the out-of-plane-spin response at 0.22 eV comes mainly from transitions involving the Rashba pair, whereas the in-plane-spin response at 0.61 eV comes from other spin-split bands. The separation of the two components depends on the stacking. Section~\ref{sec:methods} describes the calculations, and Sec.~I of the Supplemental Material (SM)\cite{SM} gives further details.

\section{Computational methods}\label{sec:methods}

\subsection{First-principles calculations}
We perform DFT calculations with the Vienna Ab initio Simulation Package (VASP)\cite{kresse1993ab}, using the projector augmented-wave method\cite{blochl1994projector,kresse1999ultrasoft}, the PBE functional\cite{perdew1996generalized}, and the DFT-D3 van der Waals correction with Becke--Johnson damping\cite{grimme2010consistent}. The plane-wave cutoff is 600 eV. The heterostructure is placed in a periodic cell with a vacuum region of about 26 \AA, and a dipole correction is applied along $z$. The atomic positions and the in-plane lattice constant are relaxed until the residual forces are below 0.01 eV/\AA, on Monkhorst--Pack grids\cite{monkhorst1976special} of up to $24\times24\times1$ $k$ points. The band structures are calculated with SOC. We obtain the Rashba parameters from non-self-consistent calculations on a fine $\mathbf{k}$ path near $\Gamma$ ($|\mathbf{k}|\le0.10$ \AA$^{-1}$ along $\Gamma$--M and $\Gamma$--K, $\Delta k=0.001$ \AA$^{-1}$). The relative energies of the six stackings in Table~S1 of the SM come from relaxations with SOC and common settings. Section~I of the SM gives further details, including the superlattice calculations.

\subsection{Wannier interpolation and optical responses}
We construct 54 maximally localized spinor Wannier functions from the Ni $d$ and Te $p$ orbitals with Wannier90\cite{pizzi2020wannier90,mostofi2008wannier90}, starting from fully relativistic calculations with Quantum ESPRESSO\cite{giannozzi2017advanced}. The FDSC and the optical charge conductivity (OCC) are evaluated with postw90 on an $800\times800\times1$ $\mathbf{k}$ mesh with a constant broadening $\eta=0.05$ eV. Section~I of the SM compares the result with the adaptive broadening of postw90\cite{yates2007spectral}, corrected for a slab. For the decomposition in Fig.~7, we write out the summand of Eq.~(\ref{eq:fdsc}) for each $\mathbf{k}$ point and band pair during the frequency scan. The sum of the contributions reproduces the spectrum to seven digits (Sec.~XI of the SM).

\subsection{Intraband terms}\label{sec:intraband}
In the constant-relaxation-time approximation, the intraband charge conductivity of the sheet is $\sigma^{\mathrm{D}}_{\alpha\beta}(\omega)=K_{\alpha\beta}\tau/(1-i\omega\tau)$, with the Drude weight
\begin{equation}
K_{\alpha\beta}=\frac{e^2}{AN_\mathbf{k}}\sum_{n\mathbf{k}}v_{n\mathbf{k},\alpha}v_{n\mathbf{k},\beta}\left(-\frac{\partial f}{\partial E}\right)_{E_{n\mathbf{k}}},
\end{equation}
where $A$ is the area of the unit cell and $v_{n\mathbf{k},\alpha}=\hbar^{-1}\partial E_{n\mathbf{k}}/\partial k_\alpha$. Each spin-split band is counted once. We obtain $K$ from BoltzWann\cite{pizzi2014boltzwann} with $\sigma^{\mathrm{2D}}=L_z\sigma^{\mathrm{3D}}$ and check it by integrating the band velocities from Wannier interpolation directly. The two results agree within 0.05\%, and $\hbar K_{xx}=\hbar K_{yy}=254$ $\mu$S\,eV and $K_{xy}=0$ are independent of the $\mathbf{k}$ mesh ($240\times240$ to $800\times800$) and of the temperature (100--300 K) within 0.3\%. The relaxation time $\tau$ is a parameter, and Sec.~I E of the SM gives the details. For the spin current, the corresponding intraband term contains $\sum_{n\mathbf{k}}\langle\hat{j}^\gamma_\alpha\rangle_{n\mathbf{k}}v_{n\mathbf{k},\beta}(-\partial f/\partial E)$. Under time reversal, $\mathbf{k}$ becomes $-\mathbf{k}$, $\langle\hat{j}^\gamma_\alpha\rangle$ is unchanged, and $v_{n\mathbf{k},\beta}$ changes sign. The contributions of $\mathbf{k}$ and $-\mathbf{k}$ therefore cancel when the relaxation time is time-reversal symmetric.

\section{Results}
\subsection{Electronic properties of NiTe and NiTe$_2$}
Figures~1(a) and 1(b) show the top views of the NiTe and NiTe$_2$ monolayers, and their side views are given in Fig.~S1 of the SM. In NiTe, two Ni layers are sandwiched between two Te layers, whereas the 1T-phase NiTe$_2$ has a single Ni layer between two Te layers. The optimized lattice constants are 3.75 \AA\ for NiTe and 3.68 \AA\ for NiTe$_2$. Layered NiTe with ABC stacking (space group $R\bar{3}m$) has been reported\cite{Dvoryankina-sov,liu2021nite}, and monolayer NiTe has been predicted to be exfoliable and dynamically stable\cite{liu2021nite}. Bulk NiTe$_2$ hosts type-II Dirac fermions close to the Fermi level and spin-polarized topological surface states\cite{xu2018topological,ghosh2019observation}. Monolayer NiTe$_2$ has been synthesized by chemical vapor deposition\cite{zhao2018synthetic}, and multilayer NiTe$_2$ adopts AA stacking with an interlayer spacing of about 2.63 \AA\cite{zheng2020emergent}. Both monolayers have nonmagnetic ground states. The bonding geometry and the magnetic calculations are given in Sec.~II of the SM.

Both NiTe and NiTe$_2$ crystallize in the trigonal space group $P\bar{3}m1$ (No.~164, point group $D_{3d}$), with a threefold rotation ($C_3$) about the out-of-plane axis and inversion ($\mathcal{P}$) symmetry. Both monolayers also preserve time-reversal symmetry ($\mathcal{T}$), and the combined $\mathcal{P}$$\mathcal{T}$ symmetry guarantees twofold spin degeneracy at every $\mathbf{k}$-point of the Brillouin zone (BZ). Figures~1(d) and 1(e) show the band structures of monolayer NiTe and NiTe$_2$. As guaranteed by the $\mathcal{P}$$\mathcal{T}$ symmetry, SOC does not lift this spin degeneracy\cite{yao2017direct}. Both monolayers are metallic, as several bands cross the Fermi level.

\subsection{NiTe/NiTe$_2$ heterostructure }
Monolayer NiTe$_2$ in the 1T phase is globally centrosymmetric, although local inversion asymmetry at specific atomic sites can generate a local Rashba effect \cite{yao2017direct}. In the heterostructure, the double-Ni-layer NiTe and the single-Ni-layer NiTe$_2$ break the inversion symmetry [see Fig.~1(f)].

The NiTe/NiTe$_2$ heterostructure may be realized from bilayer NiTe$_2$ by analogy with the PtTe/PtTe$_2$ system, in which annealing converted one PtTe$_2$ layer into PtTe\cite{feng2025giant}. The reaction pathway in the Ni--Te system remains to be established. We examine three stacking configurations of the heterostructure, because the stability and electronic structure of layered heterostructures depend on the stacking sequence\cite{ni2014stacking}.

\begin{figure*}[htb]
\includegraphics[width=\textwidth]{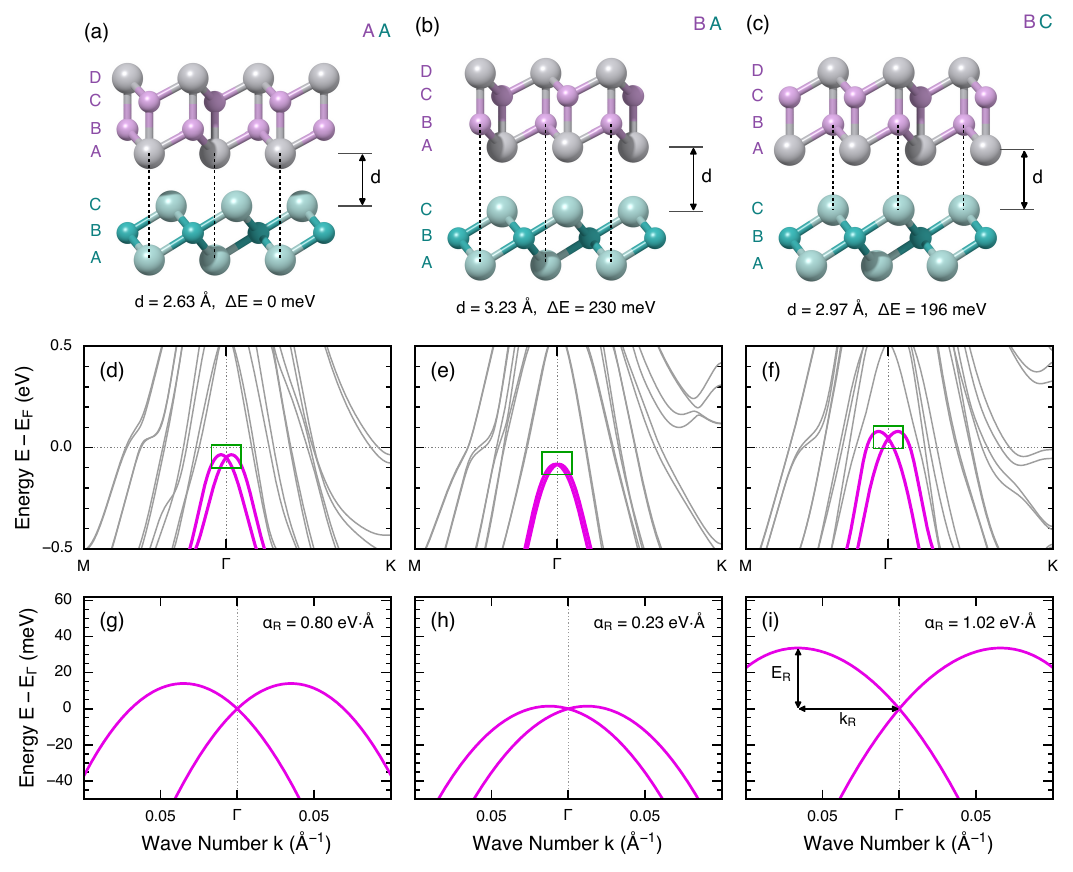}
\caption{\label{fig2} Stacking, interface, and Rashba splitting of the (a), (d), (g) AA-, (b), (e), (h) BA-, and (c), (f), (i) BC-stacked NiTe/NiTe$_2$ heterostructures. (a)--(c) Side views. The letters label the atomic planes of NiTe (violet) and NiTe$_2$ (teal), and the dotted lines join the two vertically aligned planes that name the stacking (top right, same colors). The double-headed arrows indicate the interlayer distance $d$ between the interfacial Te planes. $\Delta E$ is the total energy per unit cell relative to the AA stacking, from the relaxations with common settings in Table~S1 of the SM. (d)--(f) Band structures with SOC. The Rashba pair is shown in magenta, and the green boxes mark the ranges of (g)--(i). (g)--(i) Rashba pair near $\Gamma$ on a fine $\mathbf{k}$ path along $\Gamma$--M (left) and $\Gamma$--K (right), with the energy measured from the crossing at $\Gamma$, $E_\Gamma$. $E_R$ and $k_R$ are defined in (i). The structures, bands, and $\alpha_R$ are those of the relaxations described in the text.}
\end{figure*}

To construct the NiTe/NiTe$_2$ heterostructure, we take the NiTe$_2$ monolayer as the reference layer and consider three representative stacking configurations of the NiTe monolayer. The resulting AA-, BA-, and BC-stacked heterostructures (side views) are shown in Fig.~2(a)–2(c), respectively, while their top views are presented in Fig.~S2 of the SM. We label the atomic planes from below as A (Te), B (Ni), C (Ni), and D (Te) in NiTe and as A (Te), B (Ni), and C (Te) in NiTe$_2$. The first and second letters of a stacking label name the planes of NiTe and NiTe$_2$ whose atoms are vertically aligned [dotted lines in Figs.~2(a)--2(c)]. In the BA-stacked configuration, the interfacial Te atoms of NiTe sit directly above those of NiTe$_2$, whereas in the AA- and BC-stacked configurations they sit above the hollow sites and the Ni atoms of NiTe$_2$, respectively.
The total energy as a function of the interlayer distance $d$ (Fig.~S3 of the SM) and the optimization procedure are described in Sec.~II of the SM. The optimized interlayer distances (lattice constants) are 2.63 \AA~ (3.79 \AA), 3.23 \AA ~(3.80 \AA), and 2.97 \AA ~(3.73 \AA) for the AA-, BA-, and BC-type stacking, respectively. All three configurations are nonmagnetic.
 The binding energies, defined in Sec.~II of the SM with monolayer references at the in-plane lattice constant of each heterostructure, are $-736.1$, $-521.3$, and $-523.3$ meV per unit cell for the AA-, BA-, and BC-type stacking, respectively.
  The binding energies thus measure the interlayer interaction and exclude the strain energy of the monolayers, which differs between the stackings. We therefore compare the stability of the stackings by their total energies, because all stackings have three Ni atoms and four Te atoms per unit cell. The AA-type stacking has the lowest total energy, and its interlayer distance of 2.63 \AA~ is consistent with that of multilayer NiTe$_2$\cite{zheng2020emergent}. Among six stackings, including three with the NiTe layer rotated by 180$^\circ$ about the $z$ axis, the unrotated AA-type stacking has the lowest total energy (Sec.~II of the SM).
All three configurations have the trigonal space group $P3m1$ (No.~156; point group $C_{3v}$), with a threefold rotation about the out-of-plane axis and time-reversal symmetry, and they lack inversion symmetry.

A NiTe monolayer at the in-plane lattice constant of the AA stacking (biaxial tensile strain of about 1\%, Sec.~III of the SM) remains spin degenerate, and the spin splitting discussed below therefore originates from the inversion asymmetry at the NiTe/NiTe$_2$ interface.

\subsection{Electronic properties of NiTe/NiTe$_2$ heterostructure}

Figures~2(d)--2(f) show the band structures of the three stacking configurations with SOC, and Fig.~S9 of the SM compares them with those without SOC. Upon inclusion of SOC, band splittings emerge at several $\mathbf{k}$ points throughout the BZ. We focus on the spin splitting of the bands near the Fermi level, which occurs near the $\Gamma$ point and near the K point.
Around the $\Gamma$ point, the relevant spin-split bands are highlighted in magenta for clarity. To verify that the observed feature originates from the SOC-induced splitting of a single band, we show enlarged views of the highlighted magenta bands on a fine $\mathbf{k}$ path in Figs.~2(g)--2(i). The two branches remain continuously connected at $\Gamma$ without any intervening gap. The continuous connection shows that the two branches share a common band origin and that the splitting arises from SOC. Note that the BA-type stacking exhibits a substantially weaker spin splitting [Fig.~2(h)] than the AA- and BC-type configurations, a behavior that will be discussed later. Therefore, the following discussion primarily focuses on the AA- and BC-type stacking.
To identify the spin components contributing to this splitting, we calculate the expectation values of the spin operators (i.e., $S_x$, $S_y$, and $S_z$) using the spinor wave functions. Here, we present only the AA-type stacking configuration in Fig.~3(a), as it is the energetically most favorable structure. The corresponding results for the BC-type stacking are provided in Fig.~S7 of the SM.

As shown in the projected band structures [Fig.~3(a)], the spin splitting near the $\Gamma$ point originates predominantly from the in-plane spin components, $S_x$ and $S_y$, whereas the out-of-plane component, $S_z$, is nearly negligible. The dominance of the in-plane spin polarization indicates that the observed spin texture is primarily of Rashba type, consistent with the broken inversion symmetry of the heterostructure\cite{bychkov1984properties,vas1979spin,cheng2013spin,yao2017manipulation}. To confirm this assignment through the directional dependence of the spin in the BZ, we use the Rashba Hamiltonian without its spin-independent part:
\begin{equation}
\mathcal{H}_\textrm{R} = \alpha_\textrm{R} (k_x\sigma_\textrm{y} - k_y\sigma_\textrm{x})
\label{Eq-1}\end{equation}
where $k_x (k_y)$ and $\sigma_\textrm{x} (\sigma_\textrm{y})$ are the $x$ ($y$) components of the in-plane wave vector and the Pauli spin matrix, respectively. The term $\alpha_\textrm{R}$ is the Rashba parameter.
The model gives $\langle\sigma_x\rangle\propto\sin\theta_k$ and $\langle\sigma_y\rangle\propto-\cos\theta_k$, in agreement with the directional dependence of the DFT spin projections in Fig.~3(a). The eigenstates and spin expectation values are given in Appendix~\ref{app:rashba}.

\begin{figure*}[htb]
\includegraphics[width=\textwidth]{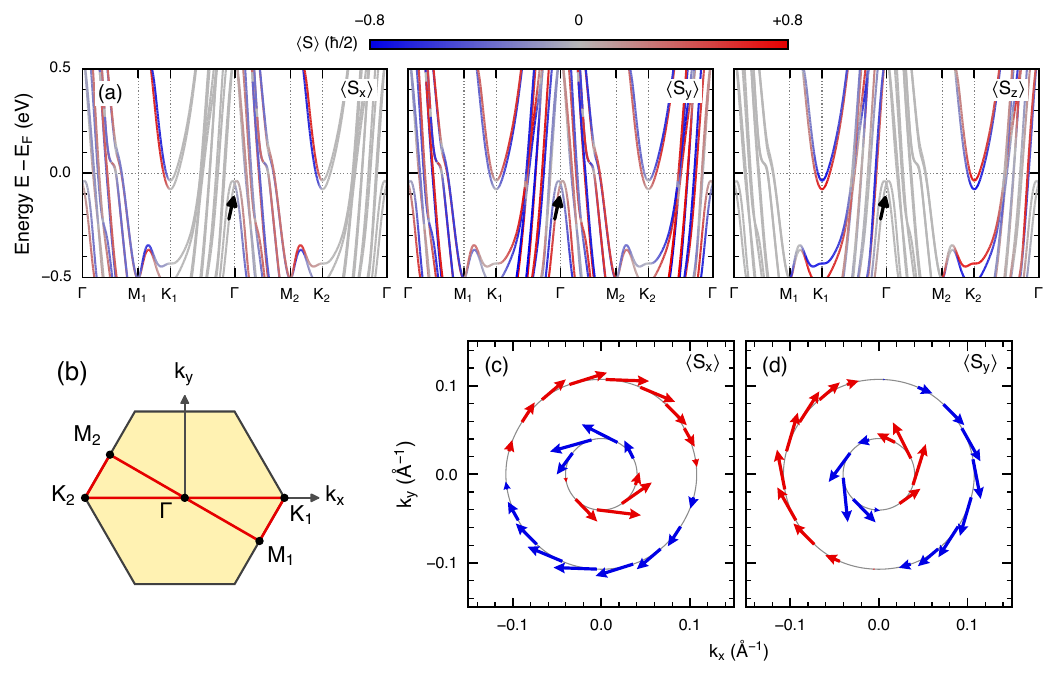}
\caption{\label{fig4} (a) Expectation values $\langle S_x\rangle$, $\langle S_y\rangle$, and $\langle S_z\rangle$ (from left to right) of the bands of the AA-stacked heterostructure along $\Gamma$--M$_1$--K$_1$--$\Gamma$--M$_2$--K$_2$--$\Gamma$, obtained from DFT. The color scale gives the expectation value projected on the atomic spheres, in units of $\hbar/2$, and the path is shown in (b). (c), (d) Spin textures of the Rashba pair on the constant-energy contours at $E_F-0.10$ eV, marked by the black arrows in (a). The arrows show the direction of the in-plane spin, and their lengths are proportional to $|\langle S_x\rangle|$ in (c) and $|\langle S_y\rangle|$ in (d). Red (blue) denotes a positive (negative) component. The pattern in (d) is that in (c) rotated by 90$^\circ$, and the inner and outer contours have opposite signs. The spins are calculated on a $35\times35$ $\mathbf{k}$-point grid with $|k_x|,|k_y|\le 0.14$ \AA$^{-1}$ and interpolated along the contours.}
\end{figure*}

Figures~3(c) and 3(d) show the spin textures of the Rashba pair on the constant-energy contours at 0.10 eV below the Fermi level, marked by the arrows in Fig.~3(a). On both contours the spin lies in the plane and is perpendicular to $\mathbf{k}$, with opposite helicities on the inner and outer contours. The out-of-plane component $|\langle S_z\rangle|$ is below 0.01 (in units of $\hbar/2$) on both contours, as expected for Rashba-type spin splitting.

Figure~2(g) shows the magnified view of the Rashba-split bands for the AA-stacked heterostructure. We evaluate the effective Rashba parameter using the relation $\alpha_R$ = 2$E_R$/$k_R$\cite{feng2025giant}, where $E_R$ is defined in Fig.~2(i) and $k_R$ is the distance from $\Gamma$ to one extremum of the split band. The calculated values of 2$E_R$ and $k_R$ are 28.0 meV and 0.035 \AA$^{-1}$ for the AA-type stacking, respectively (fine $\mathbf{k}$ path, Sec.~I of the SM). Thus, the resulting Rashba parameter is 0.80 eV$\cdot$\AA. The Rashba parameter of the AA stacking is smaller than that of MoTe$_2$/PtS$_2$ (1.03 eV$\cdot$\AA)\cite{gupta2021dictates}, but larger than those of GaSe/MoSe$_2$ (0.48 eV$\cdot$\AA)\cite{li2016two,zhang2018rashba} and MoSeTe/WSeTe (0.29 eV$\cdot$\AA)\cite{kar2024exploring}. The isolated Janus monolayers WSeTe (0.57 eV$\cdot$\AA)\cite{yang2023tunable} and MoSeTe (0.49 eV$\cdot$\AA)\cite{yang2019emerging} also have smaller values.

At larger momenta, the increasing $S_z$ component [right panel of Fig.~3(a)] requires the cubic terms allowed by $C_{3v}$ symmetry. The higher-order model and fitting procedure are given in Appendix~\ref{app:rashba}, while its symmetry derivation is provided in Sec.~V of the SM. The fits in Fig.~S8 of the SM give $\alpha_1=0.80$ eV$\cdot$\AA, which agrees with the effective value obtained above. The cubic terms account for the reduced splitting and the out-of-plane spin polarization at larger $k$. Their values depend on the fitting window and are given in Appendix~\ref{app:rashba}.

Besides the spin splitting around the $\Gamma$ point, the spin splitting at the K and K$'$ valleys is dominated by the out-of-plane spin component, $S_z$, as shown in the right panel of Fig.~3(a). The opposite spin polarization of $S_z$ at the K and K$'$ valleys is a characteristic signature of Zeeman-type spin splitting. In two-dimensional systems with broken inversion symmetry, the K and K$'$ valleys have opposite spin splittings and Berry curvatures\cite{xiao2012coupled,adhikary2024optically}.
The low-energy spin splitting around the K and K$' $ valleys can therefore be described by an effective $\mathbf{k}$$\cdot$$\mathbf{p}$ Hamiltonian as follows\cite{xiao2012coupled}: $\mathcal{H}_{\textrm{K}} = \kappa\tau\sigma_z$. Here, $\tau = \pm 1$ represents the valley index corresponding to the K and K$' $ points and $\kappa$ is the Zeeman-type SOC strength. We find that the magnitude of the spin splitting ($2\kappa$) is 41 meV. The valley-contrasting spin splitting arises from the broken inversion symmetry of the heterostructure [Fig.~1(f)].

Similar to the AA stacking, we also evaluate the Rashba parameter for the BA- and BC-stacked heterostructures [Figs.~2(h) and 2(i)]. The calculated Rashba parameters for the BC- and BA-stacked heterostructures are 1.02 and 0.23~eV$\cdot$\AA, respectively. Although the AA-stacked configuration is the most energetically favorable, the BC-stacked heterostructure exhibits the largest Rashba parameter. Because the three configurations have different optimized lattice constants and the Rashba spin splitting can be sensitive to lattice strain, we separate the effect of the stacking geometry from that of the lattice constant. We adopt the optimized lattice constant of the AA-stacked heterostructure for the BA- and BC-stacked configurations and relax only the internal atomic coordinates, which imposes a biaxial strain on them. Under these conditions, the Rashba parameter of the BC-stacked configuration decreases by about 14\% (from 1.02 to 0.88~eV$\cdot$\AA), whereas that of the BA-stacked configuration increases by about 11\% (from 0.23 to 0.26~eV$\cdot$\AA) (Sec.~VI of the SM). The lattice strain thus changes $\alpha_R$ by 11--14\%, whereas the variation among the three stacking configurations (0.23--1.02~eV$\cdot$\AA) is much larger. The stacking geometry and the resulting interfacial hybridization therefore remain the primary factors governing the Rashba effect in the NiTe/NiTe$_2$ heterostructure.

\begin{figure*}[htb]
\includegraphics[width=\textwidth]{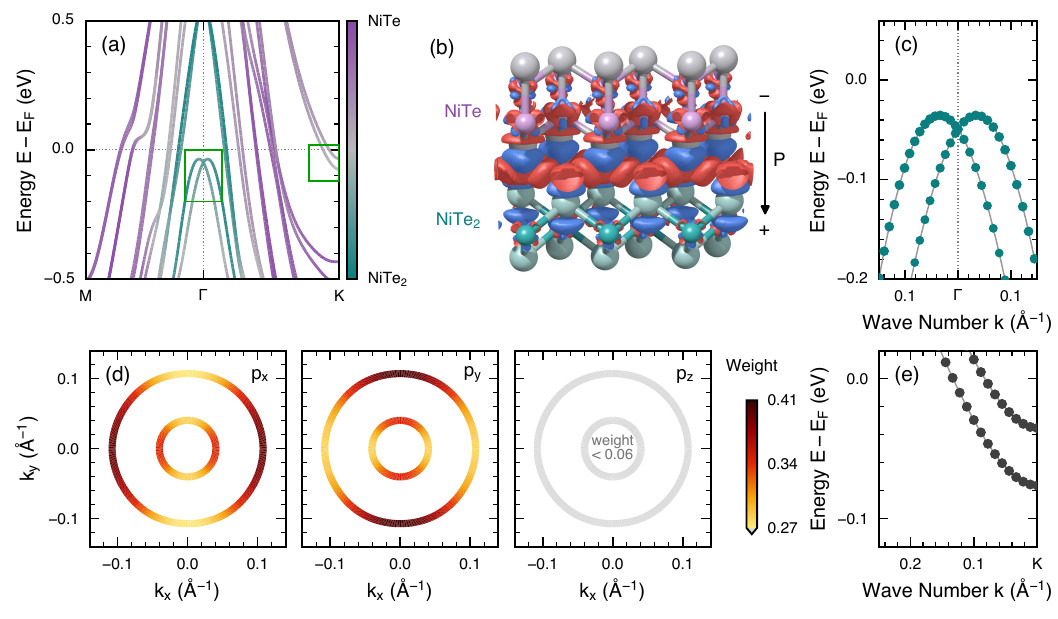}
\caption{\label{fig6} (a) Layer-projected band structure of the AA-type stacking. The color shows the fraction of the projected weight on the NiTe layer (purple) and on the NiTe$_2$ layer (teal), as in the structures, and gray indicates states extending over both layers. (b) Charge-density difference $\Delta\rho$ in the AA-type stacking, with isosurfaces at $+0.005$ (red, accumulation) and $-0.005$~$e$/\AA$^3$ (blue, depletion). About 0.02$e$ is transferred from the NiTe$_2$ layer to the NiTe layer, consistent with an out-of-plane dipole ($\mathbf{P}$), and the signs mark the charges of the two layers. (c) Rashba bands near the $\Gamma$ point [left green box in (a)]. The circle area is proportional to the weight of the two Te atoms of the NiTe$_2$ layer. (d) Weights of the Te $p_x$, $p_y$, and $p_z$ orbitals of the NiTe$_2$ layer on the constant-energy contours of the Rashba bands at 0.10~eV below the Fermi level. The color scale spans 0.27--0.41 to show the anisotropy of the $p_x$ and $p_y$ weights, and the $p_z$ weights (below 0.06) are shown in light gray. (e) Bands near the K point [right green box in (a)]. The circle area is proportional to the weight of the three Ni atoms.}
\end{figure*}

\subsection{Origin of Rashba SOC in NiTe/NiTe$_2$}
Control calculations in the SM isolate the ingredients responsible for the Rashba splitting. Centrosymmetric NiTe and NiTe$_2$ bilayers show no Rashba splitting (Fig.~S10), whereas increasing the NiTe/NiTe$_2$ interlayer separation to 5~\AA~ suppresses the splitting in both AA and BC stackings (Fig.~S11). Together, these tests identify broken inversion symmetry and interlayer hybridization as the essential ingredients.

Moreover, we analyze the layer-projected band structures of the NiTe/NiTe$_2$ heterostructure, as shown in Fig.~4(a) for the AA-stacked configuration and in Fig.~S7(d) of the SM for the BC-stacked configuration. In the AA-stacked configuration, 76\% of the projected weight (defined in Sec.~I of the SM) of the Rashba-split bands at $\Gamma$ lies on the NiTe$_2$ layer and 24\% on the NiTe layer, which indicates interlayer hybridization. The hybridization is accompanied by charge redistribution across the interface.
Figure~4(b) shows the charge-density difference $\Delta\rho$ between the heterostructure and the isolated layers (defined in Sec.~I of the SM), with charge accumulation and depletion at the interface. From the Bader charge\cite{sanville2007improved} analysis, we find that approximately 0.02$e$ is transferred from the NiTe$_2$ layer to the NiTe layer, leaving the NiTe$_2$ layer positively and the NiTe layer negatively charged [Fig.~4(b)]. The charge redistribution is consistent with an out-of-plane dipole ($\mathbf{P}$). The Bader charge transfer alone does not quantify the interfacial dipole. Here we interpret the charge transfer, together with the interlayer hybridization and the broken inversion symmetry, as consistent with the Rashba spin-orbit field.

Now, we identify the orbital contributions to the Rashba bands through the projected band structure, as shown in Fig.~4(c). %
At $\Gamma$, 40\% of the projected weight of the Rashba bands comes from the interfacial Te atom of the NiTe$_2$ layer and 30\% from its outer Te atom, whereas the interfacial Te atom of the NiTe layer contributes only 4\%. The Rashba bands thus mainly consist of the Te states of the NiTe$_2$ layer, in agreement with the layer projection in Fig.~4(a). We interpret the Rashba splitting as the splitting of these NiTe$_2$ Te states by the coupling to the NiTe layer and the broken inversion symmetry. The orbital weights locate the Rashba states but leave open which atoms produce the spin-orbit splitting. Figure~4(d) shows the orbital weights of these Te atoms on the constant-energy contours at 0.10~eV below the Fermi level, where the two Rashba branches form concentric circles. The Rashba bands mainly arise from their $p_x$ and $p_y$ orbitals.

We also investigate the origin of the spin-split bands near the K point. The projected band structure near the K point, highlighted by the right green box in Fig.~4(a), is shown in Fig.~4(e). The three Ni atoms of both layers account for 78\% and 79\% of the projected weights of the two spin-split bands at the K point, almost entirely through their $d$ orbitals. The Zeeman-type spin splitting near the K and K$'$ valleys therefore has predominantly Ni $d$-orbital character.

The much smaller Rashba spin splitting of the BA-stacked heterostructure is consistent with its larger interlayer distance (3.23~\AA, compared with 2.63~\AA\ for AA and 2.97~\AA\ for BC stacking), which weakens the interlayer hybridization. The different atomic registry of the BA stacking may also contribute.

\begin{figure*}[htb]
\includegraphics[width=\textwidth]{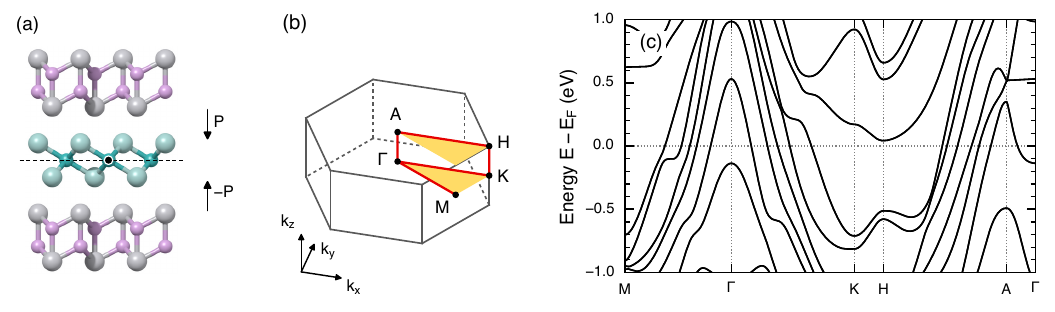}
\caption{\label{fig7} (a) Side view of the centrosymmetric NiTe/NiTe$_2$ superlattice, periodic in all three directions. The arrows show the opposite interfacial dipoles of the Type-A (upper) and Type-B (lower) interfaces. The dashed line marks the mid plane of NiTe$_2$, and the black dot marks an inversion center at a Ni atom of NiTe$_2$. (b) Brillouin zone with the high-symmetry points. (c) Band structure with SOC along M--$\Gamma$--K--H--A--$\Gamma$. Every band is twofold degenerate. The horizontal dotted line denotes the Fermi level, and the vertical dotted lines mark the high-symmetry points.}
\end{figure*}

\subsection{Rashba strength in periodic NiTe/NiTe$_2$ superlattice}
To elucidate the role of inversion-symmetry breaking in the Rashba effect, we systematically extend the NiTe/NiTe$_2$ heterostructure by stacking additional units along the $z$-axis. When NiTe and NiTe$_2$ layers are stacked, two types of interfaces arise [see Fig.~5(a)]. At a Type-A interface (NiTe above / NiTe$_2$ below), the charge transfer from NiTe$_2$ to NiTe is associated with an interfacial dipole $\mathbf{P}$ directed downward, from the negatively charged NiTe toward the positively charged NiTe$_2$. A Type-B interface (NiTe$_2$ above / NiTe below) is associated with the opposite, upward dipole. A finite slab keeps broken inversion symmetry, because its top (NiTe) and bottom (NiTe$_2$) surfaces remain inequivalent (Sec.~IX of the SM).

We first consider the double-layer ($n$ = 2) case, in which the stacking sequence is NiTe $|$ NiTe$_2$ $|$ NiTe $|$ NiTe$_2$ [see Fig.~S12(a) and (b)]. The double-layer system still belongs to the $P3m1$ space group (broken inversion symmetry), and the Rashba-split bands of its AA- and BC-stacked configurations [green ellipses in Fig.~S12(c) and (d)] yield Rashba parameters of 0.5 and 0.7 eV$\cdot$\AA~ for the AA- and BC-stacked configurations, respectively — substantially smaller than the corresponding single-heterostructure values, consistent with partial compensation of the interface asymmetry by the additional Type-B interface.

In contrast, the periodic NiTe/NiTe$_2$ superlattice has no surfaces or vacuum layers [Fig.~5(a)]. Type-A and Type-B interfaces alternate in equal numbers, and their opposite dipoles in Fig.~5(a) give zero net macroscopic polarization. Inversion symmetry is restored when the inversion centers of the NiTe and NiTe$_2$ layers lie on a common vertical axis. Inversion then maps the Type-A interface onto the Type-B interface. We construct such a superlattice, in which the interfacial Te atoms of each layer sit above the hollow sites of the neighboring layer at both interfaces, and relax its lattice constants and atomic positions with SOC and the DFT-D3 correction. The relaxed superlattice ($a = 3.80$ \AA, $c = 12.03$ \AA) has the space group $P\bar{3}m1$, with inversion centers at the Ni atom of NiTe$_2$ [black dot in Fig.~5(a)] and midway between the two Ni planes of NiTe. Its total energy is only 27 meV per unit cell higher than that of a non-centrosymmetric superlattice with a different lateral registry. The combined $\mathcal{P}\mathcal{T}$ symmetry guarantees twofold spin degeneracy at every $\mathbf{k}$-point. The band structure in Fig.~5(c) confirms the degeneracy: along the whole path, the splitting of every pair within 1 eV of the Fermi level is below 0.3 meV. The slab and superlattice calculations show that broken inversion symmetry is required for the Rashba splitting, and that among the configurations considered the single NiTe/NiTe$_2$ heterostructure exhibits the strongest Rashba SOC.

\begin{figure*}[htb]
\includegraphics[width=\textwidth]{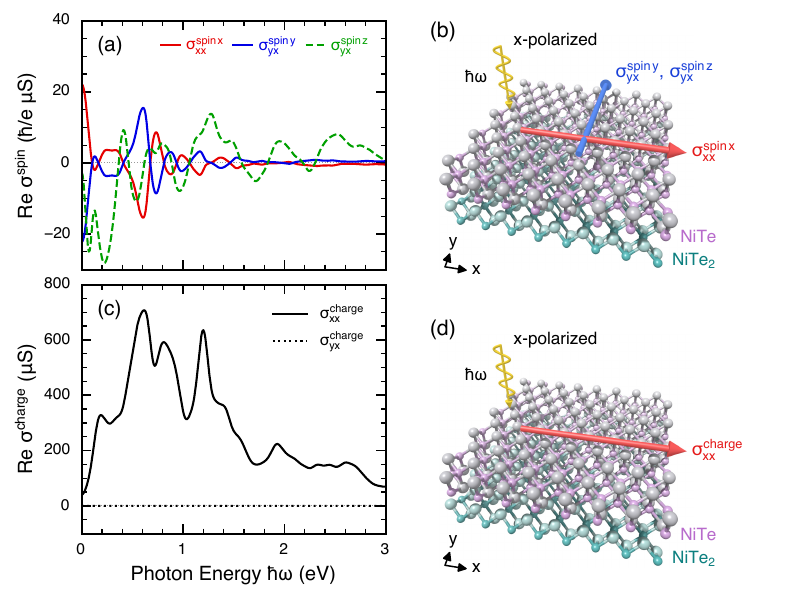}
\caption{\label{fig8}(a) Real part of the frequency-dependent spin-current conductivity of the AA-type stacking configuration for different spin components. (b) Schematic illustration of spin-current generation in the presence of $x$-polarized light. (c) Real part of the optical charge conductivity (OCC) of the AA-type stacking configuration under linearly polarized light. The spectra in (a) and (c) are calculated with a constant broadening $\eta=0.05$ eV. The remaining components of the spin- and charge-current conductivities can be obtained using the symmetry relations (see main text). (d) Schematic illustration of charge-current generation in the presence of $x$-polarized light. Note that arrows indicate the instantaneous direction of the oscillating response.}
\end{figure*}

\begin{figure*}[htb]
\includegraphics[width=\textwidth]{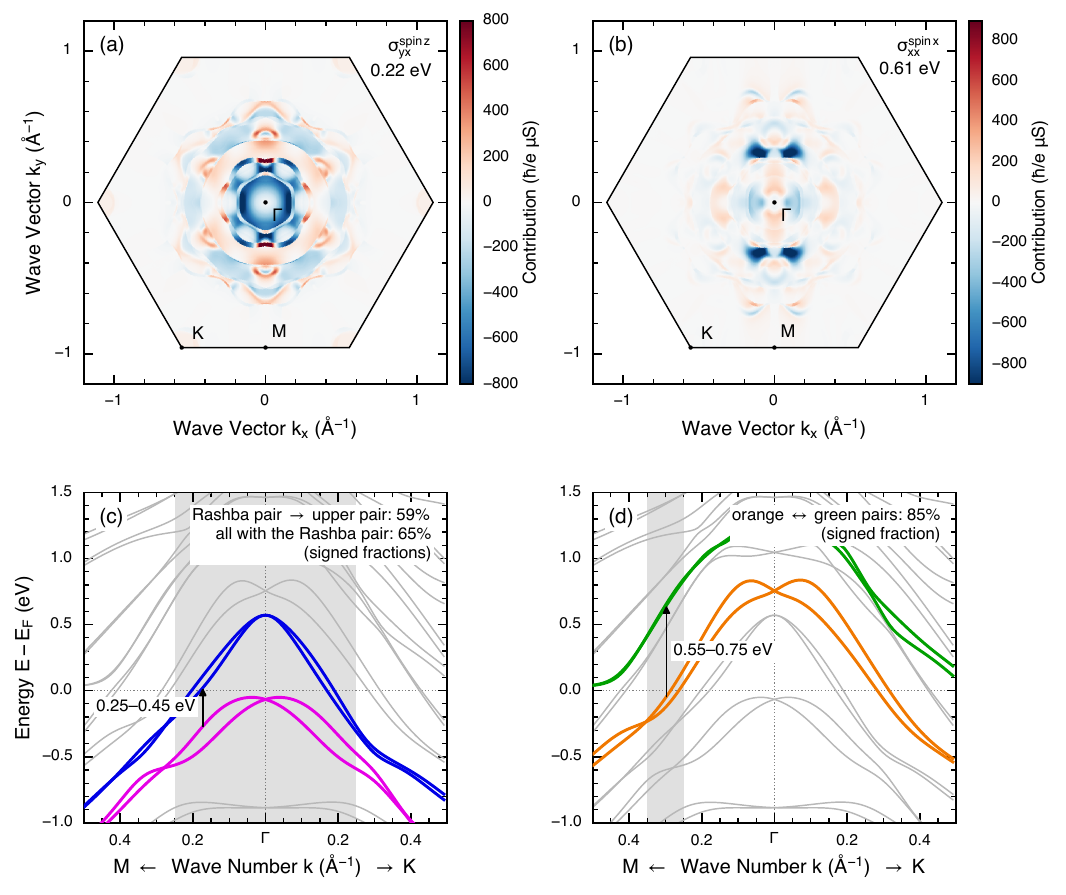}%
\caption{\label{figkres} Electronic states behind the two minima in Fig.~6(a) for the AA-stacked heterostructure. (a), (b) Contribution of each $\mathbf{k}$ point to (a) Re[$\sigma^{\mathrm{spin}\,z}_{yx}$] at $\hbar\omega=0.22$ eV and (b) Re[$\sigma^{\mathrm{spin}\,x}_{xx}$] at 0.61 eV ($\eta=0.05$ eV). The hexagon is the Brillouin zone, and the average over it gives the sheet values, $-28.1$ and $-15.4$ $(\hbar/e)\,\mu$S. (c), (d) Wannier-interpolated bands near $\Gamma$ along M--$\Gamma$--K. In (c), the Rashba pair (magenta) and the spin-split pair above it (blue) dominate, and the shaded region $|\mathbf{k}|<0.25$ \AA$^{-1}$ gives most of the minimum. In (d), the pairs 0.76 eV (orange) and 1.37 eV (green) above $E_F$ at $\Gamma$ dominate near their Fermi crossing (shaded). The arrows show representative transitions with their energy ranges, which lie above $\hbar\omega$ in (c). The percentages are signed fractions of the net value: in (c), 59\% from the transitions between the Rashba pair and the pair above it and 65\% from all transitions involving the Rashba pair; in (d), 85\% from the transitions between the two colored pairs (Sec.~XI and Table~S2 of the SM).}
\end{figure*}

\subsection{Dynamical spin conductivity of NiTe/NiTe$_2$}
Motivated by the spin-split electronic structure of the NiTe/NiTe$_2$ heterostructure,
we calculate the intrinsic interband frequency-dependent spin conductivity (FDSC) using the Kubo formula\cite{kubo1957statistical} and a Wannier-interpolated Hamiltonian\cite{qiao2018calculation,ryoo2019computation}. The response formula, operator convention, and $C_{3v}$ tensor relations are given in Appendix~\ref{app:formalism}. The Wannier construction, numerical parameters, convergence tests, and comparison with the DFT bands are provided in the SM (see Fig.~S13). In a time-reversal-symmetric system, the intraband (Drude) term of the spin conductivity vanishes in the constant-relaxation-time approximation (Sec.~\ref{sec:intraband}), and the spin spectra in Fig.~6 contain no intraband term in this approximation. We use a constant broadening $\eta=0.05$ eV for all interband transitions. Figure~6(a) shows the components $\sigma^{\mathrm{spin}\,x}_{xx}$, $\sigma^{\mathrm{spin}\,y}_{yx}$, and $\sigma^{\mathrm{spin}\,z}_{yx}$ for the AA-stacked heterostructure, one for each spin polarization. By $C_{3v}$ symmetry, $\sigma^{\mathrm{spin}\,y}_{yx}=-\sigma^{\mathrm{spin}\,x}_{xx}$. The corresponding BC-stacking results are shown in Fig.~S17(a) of the SM.

Both the AA- and BC-stacked heterostructures exhibit finite FDSC for all three spin-polarization components, with pronounced oscillatory features at low photon energies.
The simultaneous presence of in-plane ($S_x$, $S_y$) and out-of-plane ($S_z$) spin polarization components is allowed by the reduced $C_{3v}$ point-group symmetry of the heterostructure, which permits spin-current responses beyond the conventional spin Hall channel.
The band-projected kernel of the Kubo formula (Appendix~\ref{app:formalism}) resolves the response into interband transitions. Its static value along M--$\Gamma$--K (Fig.~S18 of the SM) shows large local contributions near the avoided crossings along $\Gamma$--M. We decompose the two minima in Fig.~6(a) into contributions of $\mathbf{k}$ points and band pairs at the frequencies of the minima (Fig.~7; Sec.~XI and Fig.~S19 of the SM). The minimum of $\sigma^{\mathrm{spin}\,z}_{yx}$ at 0.22 eV comes mainly from transitions at $|\mathbf{k}|<0.25$ \AA$^{-1}$ [Fig.~7(a)] from the Rashba pair to the spin-split pair 0.57 eV above $E_F$ at $\Gamma$. The transitions occur inside the Fermi contour of the upper pair, with transition energies of 0.25--0.45 eV, above the photon energy [Fig.~7(c)]. Transitions involving the Rashba pair give a signed contribution of 65\% of the minimum at $\eta=0.05$ eV, and of 52\% and 78\% at $\eta=0.02$ and 0.10 eV (Sec.~XI of the SM). Transitions between the two branches of the Rashba pair give zero at the DFT Fermi level, because both branches are occupied and the transitions $n\to m$ and $m\to n$ between two occupied states cancel in Eq.~(\ref{eq:fdsc}). The Rashba pair thus enters the response through transitions to other bands. The minimum of $\sigma^{\mathrm{spin}\,x}_{xx}$ at 0.61 eV comes mainly from transitions between two other spin-split pairs at $|\mathbf{k}|\approx0.3$ \AA$^{-1}$ near $\Gamma$--M [Fig.~7(b)], where the lower pair crosses the Fermi level [Fig.~7(d)]. At representative $\mathbf{k}$ points of the dominant regions, the four pairs have in-plane spins perpendicular to $\mathbf{k}$, the texture of the Rashba bands. The spectra in Fig.~6 give the intrinsic interband component of the frequency-dependent conductivity.

The separation of the two components depends on the stacking. In the BC stacking, the Rashba pair lies above $E_F$ at $\Gamma$ and crosses the Fermi level. Transitions involving the Rashba pair give 66\% of the minimum of $\sigma^{\mathrm{spin}\,z}_{yx}$ at 0.37 eV and 96\% of the minimum of $\sigma^{\mathrm{spin}\,x}_{xx}$ at 0.55 eV, and transitions between the two branches give 7\% and 2\%, respectively (Sec.~XI of the SM). When the Fermi level of the AA stacking is lowered by 0.10 eV in a rigid-band picture, the two branches are no longer both occupied, and transitions between them give 6\% of the response at 0.22 eV. Transitions from the Rashba pair to the pair above it remain the largest contribution in these calculations, with 69\% in the AA stacking and 43\% and 50\% in the BC stacking.

For the AA stacking, we verify that the 2D values are independent of the cell height (Sec.~XI of the SM). Under $x$-polarized light, an oscillating spin-current response is induced at the driving frequency along the $x$ direction with spin polarization along $S_x$, corresponding to $\sigma^{\mathrm{spin}\,x}_{xx}$. In addition, transverse spin-current responses are induced along the $y$ direction with spin polarizations along $S_y$ and $S_z$, corresponding to $\sigma^{\mathrm{spin}\,y}_{yx}$ and $\sigma^{\mathrm{spin}\,z}_{yx}$, respectively. Under $y$-polarized light, the $S_x$-polarized response flows along $y$ ($\sigma^{\mathrm{spin}\,x}_{yy}=-\sigma^{\mathrm{spin}\,x}_{xx}$), and the $S_y$- and $S_z$-polarized responses flow along $x$ ($\sigma^{\mathrm{spin}\,y}_{xy}=\sigma^{\mathrm{spin}\,y}_{yx}$ and $\sigma^{\mathrm{spin}\,z}_{xy}=-\sigma^{\mathrm{spin}\,z}_{yx}$). The light polarization therefore controls which spin components flow along each direction, as also found in Janus NbSSe\cite{adhikary2025optically}. Figure~6(b) schematically illustrates the spin-current responses under $x$-polarized light.

We also calculate the intrinsic interband optical charge conductivity (OCC) with the Kubo formula given in Appendix~\ref{app:formalism}\cite{kubo1957statistical,greenwood1958boltzmann}. Time-reversal and $C_{3v}$ symmetries give $\sigma_{xx}^{\mathrm{charge}}=\sigma_{yy}^{\mathrm{charge}}$ and vanishing off-diagonal components. Figure~6(c) shows the AA-stacking result, while the BC-stacking result is provided in Fig.~S17(b) of the SM. Therefore, under $x$-polarized light, a charge current flows only along $x$ [Fig.~6(d)]. The longitudinal $S_x$-polarized spin current is accompanied by a charge current, whereas the transverse $S_y$- and $S_z$-polarized spin currents have no charge-current counterpart. For the AA stacking, the charge response also contains an intraband (Drude) term, Re$\,\sigma^{\mathrm{D}}_{xx}(\omega)=\hbar K\Gamma/[\Gamma^2+(\hbar\omega)^2]$, with the sheet Drude weight $\hbar K=254$ $\mu$S\,eV and $\Gamma=\hbar/\tau$ (Sec.~\ref{sec:intraband}, and Sec.~XI and Fig.~S14 of the SM). For assumed relaxation times $\tau=5$--50 fs, the Drude term is 70--510 $\mu$S at 0.22 eV, comparable to the interband value of 320 $\mu$S, and 9--86 $\mu$S at 0.61 eV, at most 12\% of the interband value of 707 $\mu$S.

\section{Discussion}
Stacking a NiTe monolayer with two Ni planes on a NiTe$_2$ monolayer with one Ni plane breaks inversion symmetry at the interface and produces a Rashba pair whose band maximum lies 0.04 eV below the Fermi level. The Rashba parameter is 0.80 eV$\cdot$\AA\ in the most stable AA stacking and ranges from 0.23 to 1.02 eV$\cdot$\AA\ with the stacking, whereas the biaxial strain to the lattice constant of the AA stacking changes it by 11--14\% in the BA and BC stackings. The splitting decreases from a single heterostructure to a double-layer slab and vanishes in a centrosymmetric NiTe/NiTe$_2$ superlattice, as expected for an interfacial origin. The AA stacking also has opposite out-of-plane spin polarizations at the K and K$'$ valleys, with a splitting of 41 meV.

In the AA stacking, the optical spin response depends on the Rashba states in a way that differs between its components. For light linearly polarized along $x$ or $y$, the intrinsic interband spin currents have spin polarizations and directions that follow the light polarization. The $S_y$- and $S_z$-polarized spin currents flow transverse to the field without a transverse charge current, whereas the $S_x$-polarized spin current flows together with a charge current along the field. The minimum of $\sigma^{\mathrm{spin}\,z}_{yx}$ at 0.22 eV comes mainly from transitions involving the Rashba pair near $\Gamma$, whereas the minimum of $\sigma^{\mathrm{spin}\,x}_{xx}$ at 0.61 eV comes mainly from other spin-split bands near their Fermi crossing away from $\Gamma$. In the linear Rashba model, the static spin Hall response comes from interband transitions between the two branches, in the region of $\mathbf{k}$ space where only the lower branch is occupied\cite{sinova2004universal}. In the AA stacking both branches are occupied, and the Rashba pair contributes through transitions to a higher spin-split pair. In the BC stacking, transitions involving the Rashba pair give most of both minima, and the separation of the components thus depends on the stacking. The Rashba pair close to the Fermi level thus shapes the low-energy out-of-plane-spin response, and the in-plane-spin response at higher photon energies reflects a wider part of the interfacial band structure. We calculate the alternating response of the conventional spin-current operator given in Appendix~\ref{app:formalism}, which is not conserved in the presence of SOC\cite{shi2006proper}. A comparison with measured spin signals therefore requires a treatment of the boundaries, scattering, and spin torques.

The present results extend the interface route demonstrated for PtTe/PtTe$_2$\cite{feng2025giant} to a Ni-based heterostructure and bring the Rashba states close to the Fermi level. In the AA stacking and in a rigid-band picture, a chemical-potential shift of about 40 meV, for example by hole doping, is expected to reach the Rashba pair, compared with about 1 eV in PtTe/PtTe$_2$. The position of the Rashba pair is a PBE+D3 result (0.04 eV with VASP and 0.05 eV with Quantum ESPRESSO), and its dependence on the functional and the dynamical stability of the heterostructure remain to be examined. Angle-resolved photoemission can test the energy of the Rashba pair and the Rashba parameter. External electric fields, electrostatic doping, substrate-induced charge transfer, and strain are expected to tune the splitting further. The symmetry argument also applies to interfaces between bulk NiTe and bulk NiTe$_2$. The NiTe/NiTe$_2$ heterostructure is a candidate platform for optically controlled spintronics.

\begin{acknowledgments}
This work was supported by JSPS KAKENHI (Grants No. JP25K01609, No. JP22H05473, and No. JP21H01019). Numerical calculations were carried out on the Numerical Materials Simulator at the National Institute for Materials Science.
\end{acknowledgments}

\section*{Data availability}
The data generated and analyzed in this study and the scripts used for the analysis and the figures are available from the corresponding author on reasonable request.

\appendix

\section{Rashba model and higher-order fitting}\label{app:rashba}

For the linear Hamiltonian in Eq.~(\ref{Eq-1}), the eigenvalues are $\mp\alpha_R|\mathbf{k}|$ and the corresponding eigenstates may be written as
\begin{equation}
|\psi_{\pm}\rangle=\frac{1}{\sqrt{2}}
\begin{pmatrix}
1\\
\mp i e^{i\theta_k}
\end{pmatrix},
\end{equation}
where $\theta_k=\arctan(k_y/k_x)$. Consequently, $\langle\psi_+|\sigma_x|\psi_+\rangle=\sin\theta_k$ and $\langle\psi_+|\sigma_y|\psi_+\rangle=-\cos\theta_k$, reproducing the angular dependence of the DFT spin projections.

To describe the increasing out-of-plane spin component at larger $k$, we use the terms allowed through cubic order by $C_{3v}$ symmetry\cite{vajna2012higher}:
\begin{equation}
\begin{aligned}
\mathcal{H}_R={}&\alpha_1(k_x\sigma_y-k_y\sigma_x)
+\alpha_3^{(1)}(\sigma_y\cos\theta_k-\sigma_x\sin\theta_k)k^3\\
&+\alpha_3^{(2)}k^3\sigma_z\cos3\theta_k.
\end{aligned}
\label{eq:high-order-rashba}
\end{equation}
The symmetry derivation is given in Sec.~V of the SM. The squared eigenvalue is
\begin{equation}
\lambda^2=(\alpha_1k+\alpha_3^{(1)}k^3)^2+(\alpha_3^{(2)})^2k^6\cos^2 3\theta_k.
\end{equation}
We obtain $\lambda^2_{\mathrm{DFT}}=(E_+-E_-)^2/4$ from the two DFT branches. Along $\Gamma$--M$_1$, $\cos3\theta_k=0$, and the fit along this direction thus determines $\alpha_1$ and $\alpha_3^{(1)}$. Along $\Gamma$--K$_1$, $\cos3\theta_k=1$, and the remaining anisotropic term determines $|\alpha_3^{(2)}|$. Fitting over $k\leq0.1$~\AA$^{-1}$ gives $\alpha_1=0.80$ eV$\cdot$\AA, $\alpha_3^{(1)}=-8.6$ eV$\cdot$\AA$^3$, and $|\alpha_3^{(2)}|\approx4$ eV$\cdot$\AA$^3$. The cubic coefficients depend on the fitting window. For $k\leq0.08$~\AA$^{-1}$, the fit gives $\alpha_3^{(1)}=-7.6$ eV$\cdot$\AA$^3$ and $|\alpha_3^{(2)}|\approx0$, whereas $\alpha_1$ remains 0.80 eV$\cdot$\AA. Their purpose here is to quantify the departure from the linear regime and the emergence of hexagonal warping and out-of-plane spin polarization.

\section{Spin- and charge-conductivity formalism}\label{app:formalism}

For an in-plane electric field, the generalized FDSC is evaluated as\cite{kubo1957statistical,qiao2018calculation,ryoo2019computation}
\begin{widetext}
\begin{equation}
\begin{aligned}
\sigma_{\alpha\beta}^{\mathrm{spin}\,\gamma}(\omega)
=\frac{e\hbar^2}{2VN_\mathbf{k}}\sum_{\mathbf{k},n}f_{n\mathbf{k}}
\sum_{m\neq n}
\frac{-2\operatorname{Im}[\langle n\mathbf{k}|\hat{\mathcal{J}}^\gamma_\alpha|m\mathbf{k}\rangle
\langle m\mathbf{k}|\hat{\nu}_\beta|n\mathbf{k}\rangle]}
{(E_{m\mathbf{k}}-E_{n\mathbf{k}})^2-(\hbar\omega+i\eta)^2}.
\end{aligned}
\label{eq:fdsc}
\end{equation}
\end{widetext}
Here $\hat{\mathcal{J}}^\gamma_\alpha=\{\hat{\sigma}_\gamma,\hat{\nu}_\alpha\}/2$ and the physical spin-current operator is $\hat{j}^\gamma_\alpha=(\hbar/2)\hat{\mathcal{J}}^\gamma_\alpha$. We use zero-temperature occupations at the DFT Fermi energy and retain only the intrinsic interband contribution. The indices $\alpha$, $\beta$, and $\gamma$ denote the current direction, electric-field polarization, and spin polarization, respectively.

The $C_{3v}$ symmetry reduces the in-plane response to two independent components, $\sigma^{\mathrm{spin}\,x}_{xx}$ and $\sigma^{\mathrm{spin}\,z}_{yx}$ (see Fig.~S16 of the SM):
\begin{equation}
\begin{gathered}
\sigma^{\mathrm{spin}\,x}_{xx}=-\sigma^{\mathrm{spin}\,x}_{yy},\qquad
\sigma^{\mathrm{spin}\,y}_{xy}=\sigma^{\mathrm{spin}\,y}_{yx}=-\sigma^{\mathrm{spin}\,x}_{xx},\\
\sigma^{\mathrm{spin}\,z}_{xy}=-\sigma^{\mathrm{spin}\,z}_{yx},
\end{gathered}
\end{equation}
with all other in-plane components equal to zero. We report $\sigma^{\mathrm{spin}\,x}_{xx}$, $\sigma^{\mathrm{spin}\,y}_{yx}$, and $\sigma^{\mathrm{spin}\,z}_{yx}$, one component for each spin polarization. The first two are related by $\sigma^{\mathrm{spin}\,y}_{yx}=-\sigma^{\mathrm{spin}\,x}_{xx}$. The band-projected kernel $\Omega^{\mathrm{spin}\,\gamma}_{n,\alpha\beta}(\mathbf{k},\omega)$ [Eq.~(S33) of the SM] contains the contributions of all interband transitions $n\to m$ at $\mathbf{k}$. Its denominator $(E_{n\mathbf{k}}-E_{m\mathbf{k}})^2-(\hbar\omega+i\eta)^2$ enhances the response near $\hbar\omega\approx E_{m\mathbf{k}}-E_{n\mathbf{k}}$, and the real part of the response also contains dispersive contributions of transitions with $E_{m\mathbf{k}}-E_{n\mathbf{k}}\neq\hbar\omega$ (Fig.~7). A similar decomposition into interband transitions identifies the dominant contributions to the shift current in monolayer SnS\cite{kusunoki2026shift}.
The 2D sheet response is $\sigma^{\mathrm{2D}}=L_z\sigma^{\mathrm{3D}}$, where $L_z$ is the total out-of-plane length of the periodic simulation cell, not the thickness of the vacuum region. Section~XI and Fig.~S15 of the SM show the dependence on the broadening $\eta$ and the convergence with respect to the $k$-point sampling and the cell height $L_z$.

The intrinsic interband OCC is\cite{kubo1957statistical,greenwood1958boltzmann,yates2007spectral}
\begin{widetext}
\begin{equation}
\begin{aligned}
\sigma_{\alpha\beta}^{\mathrm{charge}}(\omega)
=\frac{ie^2\hbar}{N_\mathbf{k}V}\sum_{\mathbf{k},n}\sum_{m\neq n}
\frac{f_{m\mathbf{k}}-f_{n\mathbf{k}}}{E_{m\mathbf{k}}-E_{n\mathbf{k}}}
\frac{\langle n\mathbf{k}|\hat{\nu}_\alpha|m\mathbf{k}\rangle
\langle m\mathbf{k}|\hat{\nu}_\beta|n\mathbf{k}\rangle}
{E_{m\mathbf{k}}-E_{n\mathbf{k}}-(\hbar\omega+i\eta)}.
\end{aligned}
\label{eq:occ}
\end{equation}
\end{widetext}
Time-reversal symmetry forbids the antisymmetric Hall response, while $C_{3v}$ symmetry gives $\sigma_{xx}^{\mathrm{charge}}=\sigma_{yy}^{\mathrm{charge}}$ and $\sigma_{xy}^{\mathrm{charge}}=\sigma_{yx}^{\mathrm{charge}}=0$.

\bibliography{references}%

\clearpage
\onecolumngrid
\makeatletter
\newcount\smpage
\newcommand{\smpageout}[1]{%
  \thispagestyle{empty}%
  \noindent\makebox[0pt][l]{%
    \hspace*{-\dimexpr 1in+\hoffset+\ifodd\c@page\oddsidemargin\else\evensidemargin\fi\relax}%
    \raisebox{\dimexpr 1in+\voffset+\topmargin+\headheight+\headsep+\topskip-\paperheight\relax}[0pt][0pt]{%
      \includegraphics[page=#1,width=\paperwidth,height=\paperheight]{Supplemental_Material.pdf}}}%
  \par\clearpage}
\smpage=1
\loop\smpageout{\the\smpage}\advance\smpage by 1 \ifnum\smpage<22 \repeat
\makeatother

\end{document}